\documentclass[aps,pra,twocolumn,superscriptaddress,floatfix]{revtex4-2}
\usepackage{amsmath,amssymb,graphicx,bm}
\usepackage[colorlinks=true,allcolors=blue]{hyperref}

\newcommand{\tr}{\tilde\rho}
\newcommand{\tp}{\tilde p}

\begin{document}

\title{Phase-space description of Landau levels in an elastic medium with a disclination}

\author{Claudio Furtado}
\affiliation{Departamento de F\'{\i}sica, Universidade Federal da Para\'{\i}ba, Caixa Postal 5008, 58051-900 Jo\~ao Pessoa, PB, Brazil}

\date{December 29, 2026}

\begin{abstract}
We construct Wigner-type quasiprobability distributions for a charged quasiparticle in a uniform magnetic field in an elastic medium with a wedge disclination, described by the Katanaev--Volovich geometric theory of defects. The usual Weyl--Wigner construction fails on the cone, which has no global translations, an azimuthal period $2\pi\alpha$ in locally Euclidean coordinates, and a radial half-line. Using the defect-free plane as the reference, we show that in each angular-momentum sector $l$ the radial dynamics realizes the positive discrete series of $SU(1,1)$ with Bargmann index $k=(|l|/\alpha+1)/2$, so that the radial phase space is a hyperboloid of radius $|l|/2\alpha$ (instead of $|l|/2$ in the plane) on which the invariant measure coincides with the canonical Liouville measure. The $SU(1,1)$ displaced-parity kernel gives closed-form Wigner functions of all Landau levels in terms of Jacobi polynomials, but misses the radial marginal and does not exist for $l=0$. A dilation Wigner function in the canonical pair $(\ln\rho,\rho p_\rho)$, adapted to the scale invariance of the cone, has exact marginals in every sector. The $SU(1,1)$ and dilation representations disagree on how the Wigner negativity depends on the deficit angle, even when both satisfy the trace condition, so this dependence is not a signature of the defect. The representation-independent signatures, obtained in closed form, are the moments of the radial and dilation marginals, the turning points of the Bohr--Sommerfeld orbits, which are exact here, and an angular precession of frequency $\omega_c/\alpha$ restricted to orbits that enclose the defect. The precession has no analogue in the plane, where every cyclotron orbit closes, and it is the phase-space origin of the partial lifting of the Landau degeneracy. Within a Schr\"odinger description, the results apply to graphene, where pentagonal and heptagonal rings are wedge disclinations with $\alpha=5/6$ and $7/6$ and carbon nanocones realize $\alpha=1-n/6$.
\end{abstract}

\maketitle

\section{Introduction}

Topological defects modify the electronic properties of solids, and their influence on quantum dynamics has been studied extensively within the geometric theory of defects of Katanaev and Volovich~\cite{KV1992}. In this framework an elastic medium with a disclination is a locally flat space with a conical singularity, the same geometry as the spatial section of a cosmic string, while dislocations carry torsion. Exact solutions are known for bound states, Landau levels~\cite{Furtado1994}, quantum rings~\cite{AmaroNeto2016,SilvaNetto2019} and semiclassical spectra~\cite{BakkeFurtado2019}, and the defect manifests itself through Aharonov--Bohm-type holonomies~\cite{Furtado2006}.

Graphene is the material in which this geometry is most directly realized. Replacing a hexagon by a pentagon (heptagon) removes (inserts) a $60^\circ$ wedge of the honeycomb lattice, which is a wedge disclination with $\alpha=5/6$ ($7/6$). Such rings have been imaged directly in graphene layers~\cite{Hashimoto2004}, and carbon nanocones with $n=1,\dots,5$ pentagons at the apex, i.e., $\alpha=1-n/6$, are grown routinely~\cite{Krishnan1997}. In the continuum Dirac description the cone acts on the quasiparticles through its deficit angle and through a fictitious gauge flux that mixes the two valleys for odd $n$~\cite{Lammert2000,Lammert2004,Sitenko2007,Vozmediano2010}. Landau levels in disclinated graphene and in graphene-based topological insulators have been obtained exactly~\cite{AmaroNeto2016,Oliveira2017,Oliveira2020,Garcia2025}, and the electronic properties of disclinated graphene sheets have been revisited recently~\cite{Fernandez2023}. Since the squared Dirac Hamiltonian reduces each spinor component to a Landau problem of the form studied here, with an effective angular index that includes the pseudospin and valley-flux shifts, the phase-space structure we construct carries over to these systems. Wigner functions of Landau and coherent states in flat, strained graphene have recently been obtained~\cite{DiazBautista2020,DiazBautista2021}, which shows that the phase-space language is already in use for this material; what is missing is its extension to the defects that are intrinsic to curved graphene.

All of these results are formulated in configuration space. A phase-space description, in which the state is represented by a Wigner quasiprobability distribution~\cite{Wigner1932,Hillery1984}, has not been given for any of these geometries. Such a description is natural for at least three reasons. It makes the quantum--classical correspondence explicit, it provides measures of nonclassicality such as the volume of the negative part of the Wigner function~\cite{Kenfack2004}, and it is the language in which states of cold-atom and photonic simulators of curved geometries are reconstructed.

Constructing a Wigner function on a cone is not straightforward. The standard definition uses translations along straight lines, which do not exist globally on a cone. In locally Euclidean coordinates the angle has period $2\pi\alpha$ and its conjugate momentum has non-integer eigenvalues, whereas existing angle--angular-momentum Wigner functions assume period $2\pi$~\cite{Rigas2011,Kastrup2016}. Finally, the radial coordinate is confined to a half-line, on which $p_\rho$ is not self-adjoint. Phase-space formulations for curved configuration spaces~\cite{Gneiting2013,Alonso2002}, for the sphere~\cite{Kowalski2023}, for curved spacetimes and black-hole geometries~\cite{Cembranos2025} and for the Aharonov--Bohm effect~\cite{Cembranos2024} do not address the conical singularity.

In this work we solve this problem for the model system of Landau levels in the presence of a disclination~\cite{Furtado1994}. Every quantity is first constructed for the defect-free plane ($\alpha=1$), and the effect of the disclination is read off as the change from it. We show that the radial phase space of each angular-momentum sector is a hyperboloid whose size is fixed by $|l|/\alpha$ (Sec.~\ref{sec:hyperboloid}). We construct two Wigner functions, one covariant under $SU(1,1)$ and one with exact marginals (Sec.~\ref{sec:wigner}), and we explain how each is related to the conventional Wigner function of the plane. We then use the comparison between them to separate representation-dependent features from genuine signatures of the defect, and we classify the latter as qualitative or quantitative changes with respect to the plane (Sec.~\ref{sec:signatures}). Section~\ref{sec:conclusions} summarizes the physical picture, and the appendices collect an alternative construction and the numerical methods.

\section{Landau levels on the cone}
\label{sec:model}

The metric of an elastic medium with a wedge disclination along the $z$ axis is~\cite{KV1992,Furtado1994}
\begin{equation}
ds^2 = d\rho^2 + \alpha^2\rho^2 d\varphi^2 + dz^2, \qquad 0\le\varphi<2\pi,
\label{eq:metric}
\end{equation}
where $\alpha<1$ ($\alpha>1$) corresponds to the removal (insertion) of a wedge of angle $2\pi|1-\alpha|$, and $\alpha=1$ is the defect-free medium. A circle of radius $\rho$ around the defect has circumference $2\pi\alpha\rho$, so the space is flat everywhere except at the apex, where all the curvature is concentrated. We consider a particle of charge $e$ and effective mass $M$ in a uniform magnetic field $B$ along the defect and ignore the free motion along $z$. A uniform field on the cone is described by the vector potential with coordinate component $A_\varphi = \alpha B\rho^2/2$, i.e., physical component $B\rho/2$, so that the flux through a disk of radius $\rho$ equals $B$ times its conical area $\pi\alpha\rho^2$. A different choice, $A_{\hat\varphi}=B\rho/2\alpha$, was used in Ref.~\cite{Furtado1994}; it rescales $\omega_c$ by $1/\alpha$ and leaves the structure discussed below unchanged.

With $\psi = e^{il\varphi}R(\rho)$, $l\in\mathbb{Z}$, the radial equation becomes identical to the flat Landau problem with the angular quantum number replaced by
\begin{equation}
\nu = \frac{l}{\alpha}.
\label{eq:nu}
\end{equation}
Physically, a state with angular momentum $\hbar l$ on a circle of circumference $2\pi\alpha\rho$ has tangential momentum $\hbar l/\alpha\rho$, so the centrifugal barrier $\hbar^2l^2/2M\rho^2$ of the plane is enhanced to $\hbar^2l^2/2M\alpha^2\rho^2$ by a positive disclination and weakened by a negative one. We use the magnetic length $\ell_B=\sqrt{\hbar/eB}$, the cyclotron frequency $\omega_c = eB/M$ and the dimensionless canonical pair $\tr=\rho/\sqrt{2}\ell_B$, $\tp = \sqrt2\ell_B p_\rho/\hbar$, together with $\xi=\tr^{\,2}$. The normalized solutions and energies are
\begin{align}
R_{n,l} &= \Big[\frac{2\,n!}{\Gamma(n+|\nu|+1)}\Big]^{1/2} \xi^{|\nu|/2} e^{-\xi/2} L_n^{|\nu|}(\xi), \label{eq:R}\\
E_{n,l} &= \hbar\omega_c\Big(n+\frac12+\frac{|\nu|-\nu}{2}\Big), \label{eq:E}
\end{align}
with $\int_0^\infty R^2\,\tr\,d\tr=1$.

\textit{Defect-free reference.} For $\alpha=1$, Eq.~\eqref{eq:E} reduces to $E=\hbar\omega_c(N+1/2)$ with $N=n+(|l|-l)/2$ a non-negative integer. Every Landau level $N$ is then infinitely degenerate, and it contains states with $l\ge0$ ($N=n$) as well as states with $l<0$ ($N=n+|l|$). On the cone the first family is unchanged, while the second acquires the energy $\hbar\omega_c(n+1/2+|l|/\alpha)$, which coincides with a level of the integer ladder only if $|l|/\alpha$ is an integer. The defect therefore removes the coincidence of the $l<0$ states with the integer ladder and lifts the degeneracy partially [Fig.~\ref{fig:flat}(b)]. Two further consequences of Eq.~\eqref{eq:nu} will be used repeatedly. First, the $l=0$ sector does not feel the disclination at all. Second, sectors $(l,\alpha)$ and $(l',\alpha')$ with $l/\alpha=l'/\alpha'$ have identical radial physics. We return to the classical origin of this structure in Sec.~\ref{sec:signatures}.

\section{The radial phase space as a hyperboloid}
\label{sec:hyperboloid}

\subsection{Why a radial phase space}

For a particle in the plane, phase space is $\mathbb{R}^4$ with coordinates $(x,y,p_x,p_y)$, and the conventional Wigner function lives there (Sec.~\ref{sec:wignerplane}). On the cone this space is not available globally, because Cartesian coordinates and translations do not extend across the cut that defines the wedge. The cone, however, keeps the rotations about its apex. The angular momentum $\hbar l$ is therefore conserved, and for each $l$ the motion reduces to the radial degree of freedom. The resulting \emph{radial phase space} is the half-plane $\{(\tr,\tp):\tr>0\}$. A point in it specifies the distance of the particle from the defect and its radial momentum, and the classical dynamics in it is a radial oscillation between two turning points in the effective potential $\nu^2/\tr^{\,2}+\tr^{\,2}$. This reduction is exact and is the same in the plane and on the cone; the defect enters only through the value of $\nu$. Comparing radial phase spaces at equal $l$ is therefore the natural way to isolate the effect of the disclination.

The half-line raises two technical problems: the momentum $p_\rho$ is not self-adjoint on it, and the phase-space translations needed in the Weyl construction do not preserve it. Both are bypassed by working with operators that do act naturally on the half-line, namely the generators of the dynamical group of the radial problem, which we now introduce.

\subsection{$SU(1,1)$ structure}

The radial problem closes an $su(1,1)$ algebra whose Bargmann index carries the dependence on the deficit angle. In each sector, the operators
\begin{align}
K_0 &= \tfrac14\big(-\Delta_\nu + \tr^{\,2}\big), \quad K_1 = \tfrac14\big(-\Delta_\nu - \tr^{\,2}\big), \nonumber\\
K_2 &= -\tfrac{i}{2}\big(\tr\,\partial_{\tr}+1\big), \label{eq:K}
\end{align}
with $\Delta_\nu = \partial^2_{\tr} + \tr^{-1}\partial_{\tr} - \nu^2/\tr^{\,2}$, are its generators. $K_0$ is the radial Hamiltonian (kinetic plus centrifugal plus magnetic confinement), $K_0-K_1=\tr^{\,2}/2$ measures the squared distance from the defect, and $2K_2$ is the dilation (virial) operator $\tr\tp$, which generates the rescalings $\tr\to\lambda\tr$. Their Casimir operator is
\begin{equation}
K_0^2-K_1^2-K_2^2 = \frac{\nu^2-1}{4} = k(k-1), \qquad k=\frac12\Big(\frac{|l|}{\alpha}+1\Big),
\label{eq:casimir}
\end{equation}
so each sector carries the positive discrete series $D^+_k$, which exists for every real $k>0$~\cite{Bargmann1947,Perelomov1986}. The Hamiltonian is $H=\hbar\omega_c(K_0-\nu/2)$, and $K_0|k,n\rangle=(k+n)|k,n\rangle$ reproduces Eq.~\eqref{eq:E}. In the plane, $k=(|l|+1)/2$ takes only the values $1/2,1,3/2,\dots$, which is the well-known $SU(1,1)$ structure of the two-dimensional oscillator and of the Landau problem~\cite{Perelomov1986}. The disclination enters only through the Bargmann index, which becomes a continuous function of $\alpha$; in particular, $k$ is in general neither integer nor half-integer, and every construction below must be valid for arbitrary real $k$.

\subsection{Classical geometry}

To build a Wigner function we need the classical phase space on which it lives, and to identify its geometry we now take the classical limit of the algebra above. This shows that the radial phase space is a hyperboloid and fixes its radius and invariant measure. The classical counterpart is
\begin{align}
K_0 &= \tfrac14\big(\tp^{\,2}+\nu^2/\tr^{\,2}+\tr^{\,2}\big),\quad K_1 = \tfrac14\big(\tp^{\,2}+\nu^2/\tr^{\,2}-\tr^{\,2}\big), \nonumber\\
K_2 &= \tfrac12\tr\tp, \label{eq:Kcl}
\end{align}
which satisfy the $su(1,1)$ Poisson algebra and $K_0^2-K_1^2-K_2^2=\nu^2/4$. The map $(\tr,\tp)\mapsto\bm K$ is therefore a bijection of the half-plane $\tr>0$ onto the upper sheet of a hyperboloid of radius $|\nu|/2=|l|/2\alpha$. We parametrize the sheet as
\begin{equation}
\bm K = \frac{|\nu|}{2}\big(\cosh\tau,\ \sinh\tau\cos\chi,\ \sinh\tau\sin\chi\big).
\label{eq:param}
\end{equation}
Since $K_0$ is the radial energy, the level sets $\tau=\text{const}$ are the classical radial orbits. The radial action of such an orbit is $J_r=(1/2\pi)\oint\tp\,d\tr=K_0-|\nu|/2=(|\nu|/2)(\cosh\tau-1)$, so $\tau=0$ is the circular cyclotron orbit centred on the defect and $\tau$ grows as the guiding centre of the orbit moves away from it. The angle $\chi$ is the phase of the radial oscillation along the orbit.

A direct calculation of the Jacobian gives $(|\nu|/2)\sinh\tau\,d\tau\,d\chi = d\tr\,d\tp$. Since $2k-1=|\nu|$, the normalized $SU(1,1)$-invariant measure becomes
\begin{equation}
d\mu = \frac{2k-1}{4\pi}\sinh\tau\,d\tau\,d\chi = \frac{d\tr\,d\tp}{2\pi},
\label{eq:measure}
\end{equation}
which is the canonical Liouville measure with the usual factor $1/2\pi\hbar$. The radius choice $|\nu|/2$ (rather than $\sqrt{k(k-1)}$, which is imaginary for $|l|<\alpha$) is what makes this identity exact.

\textit{Comparison with the plane.} In the defect-free case the sector $l$ is a hyperboloid of radius $|l|/2$. The disclination changes the radial phase space in three ways. (i) Its size is rescaled by $1/\alpha$, so a positive disclination enlarges it and a negative one shrinks it. (ii) The Bargmann index becomes non-(half-)integer, which has consequences for the parity operator used in Sec.~\ref{sec:wigner}. (iii) The sector $l=0$, whose hyperboloid degenerates into a cone in both cases, is unaffected. All the defect-induced effects discussed below are consequences of (i) and (ii).

\section{Wigner functions}
\label{sec:wigner}

\subsection{The Wigner function in the plane and why it fails on the cone}
\label{sec:wignerplane}

For one degree of freedom on the full line, the Wigner function of a state $\psi$ is~\cite{Wigner1932,Hillery1984}
\begin{equation}
W(x,p)=\frac{1}{\pi\hbar}\int_{-\infty}^{\infty}\psi^*(x+y)\,\psi(x-y)\,e^{2ipy/\hbar}\,dy .
\label{eq:Wstd}
\end{equation}
It is real and normalized, its marginals $\int W\,dp=|\psi(x)|^2$ and $\int W\,dx=|\tilde\psi(p)|^2$ are the true position and momentum distributions, and expectation values of Weyl-ordered operators are phase-space averages. It is not a probability density, because it can take negative values; for pure states it is non-negative only for Gaussian wave functions (Hudson's theorem). Equation~\eqref{eq:Wstd} can be written as $W(x,p)=\mathrm{Tr}[\hat\rho\,\Delta(x,p)]$ with the kernel $\Delta(x,p)=(1/\pi\hbar)\,D(x,p)\,\Pi\,D^\dagger(x,p)$, where $D$ is the phase-space displacement operator and $\Pi$ the parity about the origin. This form shows the two ingredients of the construction: a group of transformations that moves the origin of phase space to every point (the Heisenberg--Weyl translations), and a reflection about the origin. The general framework, in which a kernel is required to be linear, real, normalized, covariant under a group and to satisfy the trace (overlap) condition, is the Stratonovich--Weyl correspondence~\cite{Seyfarth2020}; the $SU(1,1)$ case has been developed further recently, including a scheme for its direct sampling~\cite{Fabre2023} and an analysis of Wigner negativity for states of the discrete series~\cite{Klimov2026}.

For Landau levels in the plane the conventional Wigner function on $\mathbb{R}^4$ is known in closed form. In the symmetric gauge the Landau problem separates into a cyclotron oscillator with quantum number $N=n+(|l|-l)/2$ and a guiding-centre oscillator with quantum number $m=n+(|l|+l)/2$, and the Wigner function is the product of two Fock-state Wigner functions, $W_N W_m$, with $W_j(z)=(-1)^j\pi^{-1}e^{-2|z|^2}L_j(4|z|^2)$ in the complex phase-space variable $z$ of each oscillator. The negativity of such a state is that of Fock states; for instance $|1\rangle$ has negativity volume $2e^{-1/2}-1\approx0.213$~\cite{Kenfack2004}.

On the cone neither ingredient is available. There is no global group of translations, so even though a reflection about the apex exists (the rotation by half of the total angle), it cannot be transported to the other points of the cone. What the cone keeps are the rotations about the apex and, because the metric~\eqref{eq:metric} is invariant under $\rho\to\lambda\rho$, the dilations. We therefore replace the Heisenberg--Weyl group by groups that survive the defect. In Sec.~\ref{sec:WH} we use the dynamical group $SU(1,1)$ of each radial sector, and in Sec.~\ref{sec:WD} we use the dilations, which become ordinary translations in the variable $\ln\rho$. In both cases the defect-free reference is obtained by setting $\alpha=1$ in the same construction, so that the two Wigner functions can be compared sector by sector with the plane.

\subsection{$SU(1,1)$ Wigner function}
\label{sec:WH}

Our first construction replaces the Heisenberg--Weyl translations by the $SU(1,1)$ transformations of each sector, so that the Wigner function is defined on the hyperboloid of Sec.~\ref{sec:hyperboloid}. We obtain it in closed form for every Landau level and then examine its marginals and its behaviour at $l=0$. We use the displaced-parity kernel of Ref.~\cite{Seyfarth2020}, which is the $SU(1,1)$ analogue of the kernel above: $w(\zeta)=2S(\zeta)\Pi S^\dagger(\zeta)$, where $S(\zeta)=\exp(\zeta K_+-\zeta^*K_-)$ with $\zeta=(\tau/2)e^{i\chi}$ is the hyperbolic ``displacement'' that moves the vertex of the hyperboloid to the point $(\tau,\chi)$, and $\Pi=(-1)^{K_0-k}$ is the $SU(1,1)$ parity, the reflection about the vertex. Writing the parity with $K_0-k$ makes the kernel well defined for non-half-integer $k$, which is precisely the conical case. The Wigner function of a density operator $\hat\rho$ is then $W_{\rm H}(\tau,\chi)=\mathrm{Tr}[\hat\rho\,w(\zeta)]$.

For a Landau level, $\hat\rho=|k,n\rangle\langle k,n|$, the expression simplifies in three steps. Since $\Pi K_\pm\Pi=-K_\pm$, one has $\Pi S^\dagger(\zeta)=S(\zeta)\Pi$, and therefore $w(\zeta)=2S(2\zeta)\Pi$. Next, $\Pi|k,n\rangle=(-1)^n|k,n\rangle$, so $W_{\rm H}=2(-1)^n\langle k,n|S(2\zeta)|k,n\rangle$. Finally, the diagonal matrix element of $S(2\zeta)$ does not depend on $\chi$ and is a Bargmann function of the hyperbolic angle $|2\zeta|=\tau$~\cite{Bargmann1947,Perelomov1986}, which gives
\begin{equation}
W_{\rm H}^{(n,l)}(\tau) = 2(-1)^n\,\mathrm{sech}^{2k}\tau\;P_n^{(0,\,2k-1)}\!\big(1-2\tanh^2\tau\big),
\label{eq:WH}
\end{equation}
where $P_n^{(a,b)}$ are Jacobi polynomials. We verified Eq.~\eqref{eq:WH} against direct exponentiation of truncated $K_\pm$ matrices to ten digits. $W_{\rm H}$ is normalized with respect to $d\mu$ for all $\alpha$ and depends only on $K_0$, i.e., it is constant along the classical radial orbits and uniformly distributed in the radial phase $\chi$, as expected for a stationary state. It is real, normalized and covariant, but it satisfies the trace condition only asymptotically: for $n=0$, Eq.~\eqref{eq:WH} gives $\int W_{\rm H}^2\,d\mu=2(2k-1)/(4k-1)$ instead of $1$, and this value tends to $1$ only for $k\to\infty$, where the hyperboloid is locally flat. $W_{\rm H}$ is therefore one possible covariant choice, and overlaps of states must not be computed from it at finite $k$. A covariant function that satisfies the trace condition for every $k$ is the self-dual member of the family of Ref.~\cite{Klimov2026}, which we denote $W_{\rm T}$. It is obtained from the Husimi function $Q$ as $W_{\rm T}=\Phi_k^{-1/2}Q$, where $\Phi_k$ acts on the eigenfunctions of the Laplacian of the hyperboloid with eigenvalue $-(\lambda^2+1/4)$ as multiplication by
\begin{equation}
\Phi_k(\lambda)=\frac{(2k-1)\,|\Gamma(2k-\frac12+i\lambda)|^2}{\Gamma(2k)^2}.
\label{eq:Phi}
\end{equation}
This expression holds for every real $k>1/2$ and can therefore be used on the cone. $W_{\rm T}$ has to be evaluated numerically, and we use it in Sec.~\ref{sec:signatures} to test the conclusions on the negativity. In $W_{\rm H}$ the ground state of each sector, $2\,\mathrm{sech}^{2k}\tau$, is positive and peaked on the circular orbit $\tau=0$; it is the analogue of the Gaussian ground state in the plane. In the plane, Eq.~\eqref{eq:WH} holds with $k=(|l|+1)/2$; the disclination enters only through the exponent $2k$ and the Jacobi index $2k-1$.

\begin{figure*}[t]
\includegraphics[width=0.9\textwidth]{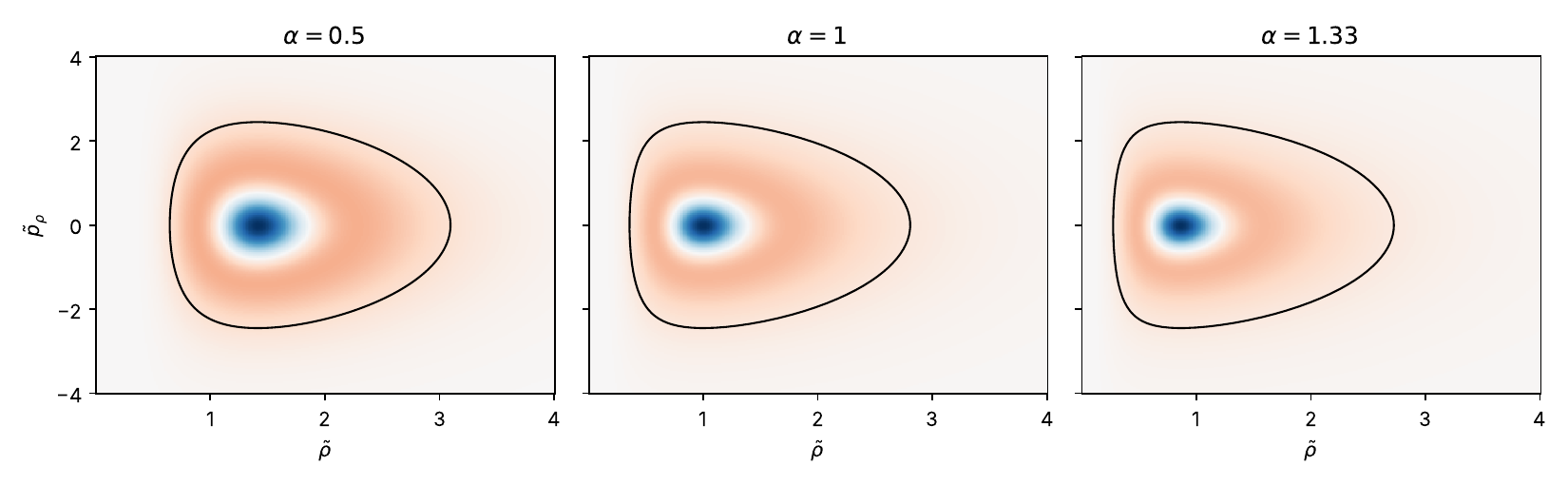}
\caption{$SU(1,1)$ Wigner function $W_{\rm H}$ of the Landau level $n=1$, $l=1$, pulled back to the radial phase space $(\tr,\tp)$ (dimensionless distance from the defect and radial momentum), for a positive disclination ($\alpha=1/2$, three-pentagon graphene cone), the defect-free plane ($\alpha=1$, central panel, reference) and a negative disclination ($\alpha=4/3$, two heptagons). Red (blue) denotes positive (negative) values. The black line is the Bohr--Sommerfeld orbit $K_0=k+n$. Relative to the plane, the positive disclination pushes the whole distribution away from the defect ($\tr\to0$), and the negative disclination pulls it towards the defect.}
\label{fig:su11}
\end{figure*}

Pulled back to $(\tr,\tp)$ through Eqs.~\eqref{eq:Kcl}--\eqref{eq:param}, $W_{\rm H}$ is normalized with the canonical measure (Fig.~\ref{fig:su11}), but its marginal $\int W_{\rm H}\,d\tp/2\pi$ is not the radial density $R^2\tr$. Deviations are of order one; for instance $0.43$ versus $0.37$ at $\tr=1$ for $n=0$, $\nu=2$. This is expected, since $\tr^{\,2}=2(K_0-K_1)$ is a light-like direction on the hyperboloid and the kernel guarantees only group covariance, not the correct marginals along non-compact directions.

$W_{\rm H}$ also does not exist for $l=0$, in the plane as well as on the cone. There $k=1/2$, the quantum Casimir is negative, the classical hyperboloid degenerates into the light cone, and the weight escapes to infinity. For $n=0$,
\begin{equation}
\int_{\tau<T}W_{\rm H}\,d\mu = 1-(\cosh T)^{1-2k}\xrightarrow{k\to1/2}0
\label{eq:escape}
\end{equation}
for every finite $T$.

\subsection{Dilation Wigner function with exact marginals}
\label{sec:WD}

\begin{figure*}[t]
\includegraphics[width=0.9\textwidth]{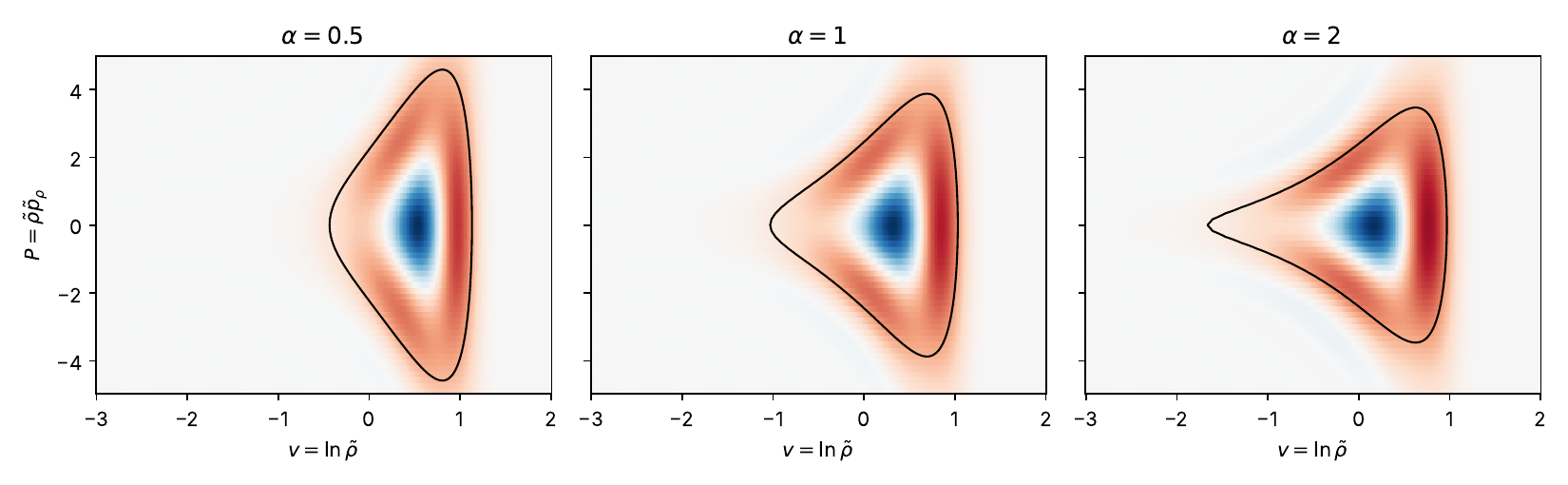}
\caption{Dilation Wigner function $W_{\rm D}$ for $n=1$, $l=1$ and $\alpha=1/2$ (positive disclination), $1$ (no defect) and $2$ (negative disclination, chosen large to make the trend visible), with the Bohr--Sommerfeld orbit (black). The horizontal axis is the logarithmic distance from the defect, which sits at $v\to-\infty$; the vertical axis is the dilation momentum. For $\alpha<1$ the orbit and the distribution move away from the defect; for $\alpha>1$ the orbit develops a cusp towards it.}
\label{fig:dil}
\end{figure*}

The marginal problem is solved by using the dilation symmetry of the cone. We change to the canonical pair
\begin{equation}
v=\ln\tr,\qquad P=\tr\,\tp ,
\label{eq:vP}
\end{equation}
which maps the half-line onto the full line, with the cone apex at $v\to-\infty$. In this pair a dilation $\tr\to\lambda\tr$ is the translation $v\to v+\ln\lambda$, so the cone's surviving symmetry plays the role that ordinary translations play in Eq.~\eqref{eq:Wstd}. The function $\chi(v)=e^{v}R(e^{v})$ is normalized on $\mathbb{R}$, and its conjugate momentum operator $-i\,d/dv$ acts on $R$ as $-i(\tr\partial_{\tr}+1)=2K_2$, the dilation generator. Physically, $P$ measures the rate at which the particle moves away from ($P>0$) or towards ($P<0$) the defect, in units of its distance. We define, following the construction of Twamley for two-dimensional systems~\cite{Twamley1997} and here extended to non-integer $\nu$,
\begin{equation}
W_{\rm D}(v,P)=\frac1\pi\int_{-\infty}^{\infty}\chi^*(v+y)\,\chi(v-y)\,e^{2iPy}\,dy ,
\label{eq:WD}
\end{equation}
which is Eq.~\eqref{eq:Wstd} applied to $\chi(v)$. Being an ordinary Wigner function on $\mathbb{R}$, $W_{\rm D}$ inherits all its properties: it reproduces the radial density in $v$ and the distribution of $2K_2$ in $P$ exactly, for every $\nu\ge0$, it satisfies the trace condition exactly, $2\pi\int W_{\rm D}^{(a)}W_{\rm D}^{(b)}\,dv\,dP=|\langle a|b\rangle|^2$ for states of the same sector, and Hudson's theorem applies to it. Because $\chi\sim e^{(|\nu|+1)v}$ as $v\to-\infty$, the construction includes the $l=0$ sector. The classical Hamiltonian reads $K_0=[(P^2+\nu^2)e^{-2v}+e^{2v}]/4$, and $W_{\rm D}$ concentrates along the orbit $K_0=k+n$ (Fig.~\ref{fig:dil}). The construction is related to the affine Wigner distribution~\cite{Berge2019}. Numerically, for $l=0,1,2$, $n=0,1,2$ and $1/2\le\alpha\le2$, the normalization equals $1$ and the marginals agree with the exact distributions to better than $10^{-13}$ (Appendix~\ref{app:num}).

\subsection{Negativity as a measure of nonclassicality}
\label{sec:neg}

The negative regions of a Wigner function have no classical counterpart: a classical statistical ensemble is described by a non-negative density in phase space, and negative values signal quantum interference between different parts of the state. A standard global measure is the negativity volume~\cite{Kenfack2004}
\begin{equation}
\delta=\frac12\Big(\int|W|\,d\mu-1\Big),
\label{eq:delta}
\end{equation}
the integrated weight of the negative part. It vanishes for non-negative Wigner functions and grows with the amount of interference. In the plane, the state with $N=m=0$ is Gaussian and has $\delta=0$, whereas any excitation of either oscillator produces negative rings, just as for Fock states.

Two facts must be kept in mind when $\delta$ is used to characterize a defect. First, $\delta$ is a functional of a chosen Wigner function, and different admissible kernels can give different values for the same state. Second, the expected behaviour without a defect is not ``zero'' but the value of the same quantity at $\alpha=1$. A defect-induced effect is therefore a change $\delta(\alpha)-\delta(1)$, and it is meaningful only if its sign and size do not depend on the kernel. We test this in Sec.~\ref{sec:signatures}.

For $W_{\rm H}$ the negativity of the first excited level has a closed form,
\begin{equation}
\delta_1 = 2\Big(\frac{2k}{2k+1}\Big)^{(2k+1)/2}-1 \xrightarrow{k\to\infty} 2e^{-1/2}-1\approx 0.213 ,
\label{eq:delta1}
\end{equation}
and grows monotonically with $k$, i.e., with $1/\alpha$ (Table~\ref{tab:neg}). The large-$k$ limit coincides with the negativity of the Fock state $|1\rangle$, as it should: far from the vertex the hyperboloid is locally flat and the $SU(1,1)$ kernel contracts to the Heisenberg--Weyl kernel of the plane. For $W_{\rm T}$ and $W_{\rm D}$, $\delta$ is computed numerically. Because $\chi(v)$ is not a Gaussian in $v$, Hudson's theorem implies that even the ground state of each sector has a small negativity in this representation; we find $\delta=0.0069$ for $n=0$, $l=1$ in the plane and $0.0024$ ($0.0128$) for $\alpha=1/2$ ($2$). This is an explicit example of a kernel-dependent feature, since the same states have $\delta=0$ in $W_{\rm H}$ and $W_{\rm T}$.

\textit{Choice of states and parameters.} Throughout, we illustrate the results with the level $n=1$, $l=1$. It is the lowest state that has a negative region in all representations ($n=0$ is positive in $W_{\rm H}$ and $W_{\rm T}$), and $|l|=1$ is the lowest angular momentum that feels the defect ($l=0$ is blind to it). The values of $\alpha$ are taken from graphene: $\alpha=1/2$, $2/3$ and $5/6$ correspond to graphene cones with three, two and one pentagons, $\alpha=7/6$ and $4/3$ to one and two heptagons, and $\alpha=1$ to the defect-free reference. The values $\alpha=0.6$, $0.75$, $1.5$ and $2$ that appear in Fig.~\ref{fig:neg} are additional sampling points used only to show that the trends are smooth and monotonic; $\alpha=2$ is also used in Figs.~\ref{fig:dil} and \ref{fig:flat} as a large excess angle that makes the direction of the change visible by eye. Since $\nu=l/\alpha$, results for other $(l,\alpha)$ with the same ratio are identical.

\begin{table}[b]
\caption{Negativity volume $\delta$ of the $n=1$, $l=1$ Landau level in the three representations. The row $\alpha=1$ is the defect-free reference. The values $\alpha=1/2$, $2/3$, $5/6$ correspond to graphene cones with three, two and one pentagons, and $\alpha=7/6$ and $4/3$ to one and two heptagons; $\alpha=2$ is shown to make the trend visible. The numerical uncertainty of the $W_{\rm T}$ and $W_{\rm D}$ values is below $10^{-4}$ (Appendix~\ref{app:num}).}
\label{tab:neg}
\begin{ruledtabular}
\begin{tabular}{ccccc}
$\alpha$ & $k$ & $\delta$ ($W_{\rm H}$) & $\delta$ ($W_{\rm T}$) & $\delta$ ($W_{\rm D}$) \\
\hline
1/2 & 1.500 & 0.125 & 0.196 & 0.211 \\
2/3 & 1.250 & 0.110 & 0.189 & 0.213 \\
5/6 & 1.100 & 0.098 & 0.182 & 0.216 \\
1   & 1.000 & 0.089 & 0.176 & 0.218 \\
7/6 & 0.929 & 0.081 & 0.171 & 0.219 \\
4/3 & 0.875 & 0.074 & 0.166 & 0.221 \\
2   & 0.750 & 0.056 & 0.149 & 0.226 \\
\end{tabular}
\end{ruledtabular}
\end{table}

\section{Signatures of the defect}
\label{sec:signatures}

We now ask which features of the phase-space description are genuine signatures of the disclination. We apply two criteria. A signature must not depend on the choice of Wigner kernel, and it must be stated as a change with respect to the defect-free value at the same $l$ and $n$. We also distinguish \emph{quantitative} changes, in which a quantity that exists in the plane shifts continuously with $\alpha$, from \emph{qualitative} changes, in which a property of the plane is lost or a new one appears. The results are summarized in Table~\ref{tab:summary}.

\subsection{Negativity is representation dependent}

\begin{figure}[t]
\includegraphics[width=\columnwidth]{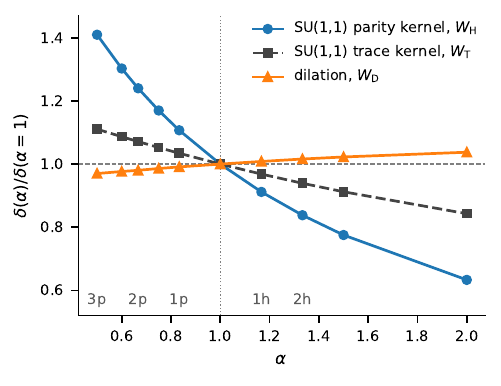}
\caption{Negativity volume of the $n=1$, $l=1$ level as a function of $\alpha$, divided by its defect-free value $\delta(\alpha=1)$ in the same representation (dashed line; the absolute values are given in Table~\ref{tab:neg}). Labels at the bottom mark the graphene values: three, two and one pentagons (3p, 2p, 1p) and one and two heptagons (1h, 2h). $W_{\rm T}$ and $W_{\rm D}$ satisfy the trace condition exactly. The opposite trends show that the negativity is not a representation-independent signature of the disclination.}
\label{fig:neg}
\end{figure}

Table~\ref{tab:neg} and Fig.~\ref{fig:neg} show that the $SU(1,1)$ and dilation Wigner functions disagree on how the negativity depends on the deficit angle. A positive disclination ($\alpha<1$) increases $\delta$ relative to the plane in $W_{\rm H}$ and $W_{\rm T}$, by $41\%$ and $11\%$ for the three-pentagon cone, while in $W_{\rm D}$ it decreases $\delta$, by $3\%$. The opposite trends can be traced to the kernels. In $W_{\rm H}$ and $W_{\rm T}$ the kernel is attached to the hyperboloid, whose size grows with $1/\alpha$, and as $k$ increases the negativity approaches its flat-space Fock value from below. In $W_{\rm D}$ the kernel is attached to the logarithmic coordinate, in which a larger $|\nu|$ makes $\chi(v)$ closer to a Gaussian and therefore less negative. The disagreement is not caused by the failure of the trace condition in $W_{\rm H}$, because $W_{\rm T}$ and $W_{\rm D}$ both satisfy it exactly and still give opposite signs. They differ in the group under which they are covariant, $SU(1,1)$ for $W_{\rm T}$ and the translations in $(v,P)$ for $W_{\rm D}$. We found the same opposite trends for $(n,l)=(1,2)$ and $(2,1)$. The sign of the effect therefore depends on the symmetry on which the representation is built, and it cannot be assigned to the defect alone. The negativity of the state is of course present in all cases, and the state is nonclassical whatever $\alpha$; what fails is the attempt to attribute the \emph{change} of negativity to the defect. We therefore look for quantities that do not depend on the choice of kernel.

\begin{figure}[t]
\includegraphics[width=\columnwidth]{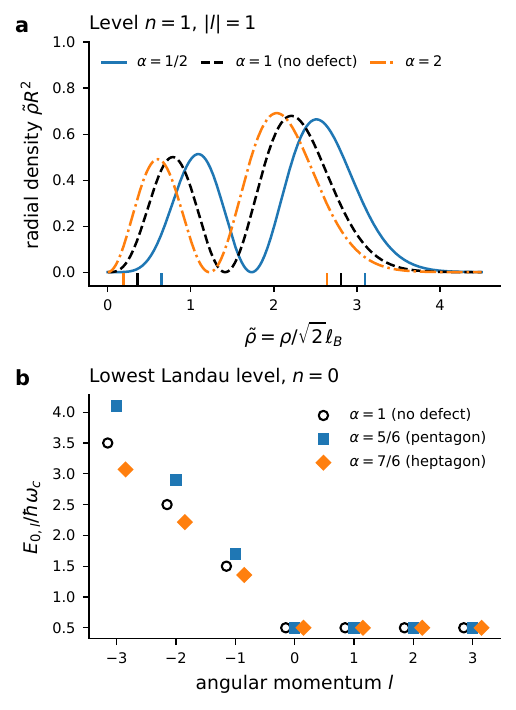}
\caption{Direct comparison with the defect-free plane. (a) Radial density $\tr R^2$ of the level $n=1$, $|l|=1$ for $\alpha=1/2$, $1$ (dashed, no defect) and $2$; ticks on the horizontal axis mark the Bohr--Sommerfeld turning points $\sqrt{\xi_\pm}$ of Eq.~\eqref{eq:turning}. The mean $\langle\xi\rangle$ is $5$, $4$ and $3.5$, respectively. (b) Energies of the lowest Landau level, $n=0$, versus angular momentum in the plane (open circles) and for one pentagon ($\alpha=5/6$) and one heptagon ($\alpha=7/6$). Points are slightly offset horizontally for visibility. The $l\ge0$ branch remains degenerate; the $l<0$ branch, whose orbits enclose the defect, is shifted.}
\label{fig:flat}
\end{figure}

\subsection{Moments of the marginals}

The first kernel-independent quantities we examine are the moments of the marginal distributions, that is, the mean and the variance of the squared distance from the defect and of the dilation momentum. The marginals are the observable content of any Wigner function: they can be measured without reference to a kernel, and $W_{\rm D}$ reproduces them exactly, so their moments are representation independent. The $SU(1,1)$ algebra of Sec.~\ref{sec:hyperboloid} gives them in closed form,
\begin{align}
\langle\xi\rangle &= 2n+\frac{|l|}{\alpha}+1, \label{eq:mom1}\\
\mathrm{Var}(\xi) &= \langle P^2\rangle = 2n^2+2n\Big(\frac{|l|}{\alpha}+1\Big)+\frac{|l|}{\alpha}+1 . \label{eq:mom2}
\end{align}
The equality of the two variances follows from $\langle K_1^2\rangle=\langle K_2^2\rangle$ in eigenstates of $K_0$, because $\xi=2(K_0-K_1)$ and $P=2K_2$. We verified Eqs.~\eqref{eq:mom1} and \eqref{eq:mom2} numerically from the marginals of $W_{\rm D}$.

In the plane, $\langle\xi\rangle=2n+|l|+1$. The defect shifts the mean squared distance by $\Delta\langle\xi\rangle=|l|(1/\alpha-1)$, which is positive for a positive disclination: the enhanced centrifugal barrier of Sec.~\ref{sec:model} pushes each state away from the defect. For $n=1$, $l=1$ the mean value is $4$ in the plane, $5$ for $\alpha=1/2$ and $3.5$ for $\alpha=2$, and the relative width $\sqrt{\mathrm{Var}(\xi)}/\langle\xi\rangle$ goes from $0.707$ to $0.663$ and $0.728$, respectively: a positive disclination also sharpens the radial distribution. Figure~\ref{fig:flat}(a) shows the corresponding radial densities. These are quantitative changes that vanish for $l=0$ and scale with $|l|$.

\subsection{Bohr--Sommerfeld orbits}

The second set of kernel-independent quantities comes from the classical orbits. For a stationary state, semiclassical theory predicts that the Wigner function concentrates along the classical orbit whose action satisfies the Bohr--Sommerfeld quantization condition. This orbit is the classical skeleton shared by $W_{\rm H}$ and $W_{\rm D}$, so anything read from it cannot depend on the kernel. In the present problem it is, moreover, not an approximation. The radial action is $J_r=K_0-|\nu|/2$, and the condition $J_r=n+1/2$ gives $K_0=k+n$, which is exactly the quantum eigenvalue of $K_0$; we confirmed $J_r=n+1/2$ by direct numerical integration to ten digits for several non-integer $\nu$. The orbit is exact because the classical centrifugal term $\nu^2/\tr^{\,2}$ already contains the Langer-type correction of the two-dimensional problem. These are the black curves of Figs.~\ref{fig:su11} and \ref{fig:dil}. In $W_{\rm H}$ they are level curves of the Wigner function, and in $W_{\rm D}$ they are the ridge of the distribution.

The representation-independent quantities they provide are the turning points, the minimal and maximal distances from the defect reached by the classical motion,
\begin{equation}
\xi_\pm = \Big(2n+\frac{|l|}{\alpha}+1\Big)\pm\sqrt{\Big(2n+\frac{|l|}{\alpha}+1\Big)^2-\frac{l^2}{\alpha^2}} .
\label{eq:turning}
\end{equation}
The midpoint of the orbit coincides with $\langle\xi\rangle$, and the turning points mark the boundaries of the classically allowed region in Fig.~\ref{fig:flat}(a). In the plane the same formula holds with $\alpha=1$. A positive disclination moves both turning points outward, so the orbit and the quantum distribution are displaced together; it is a quantitative change.

\subsection{Precession and degeneracy}

\begin{figure*}[t]
\includegraphics[width=0.9\textwidth]{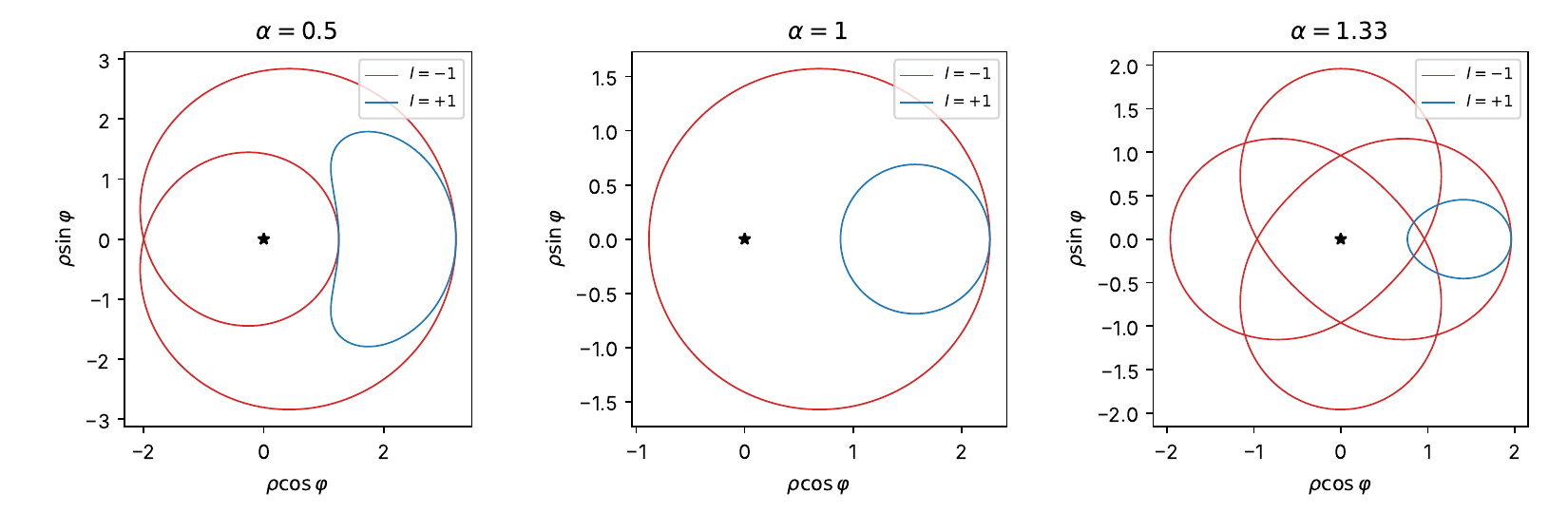}
\caption{Classical cyclotron orbits on the cone, drawn in the coordinates $(\rho\cos\varphi,\rho\sin\varphi)$, for $\alpha=1/2$, $1$ (defect-free reference) and $4/3$. Orbits with $l=+1$ (blue) do not enclose the apex (star) and close; orbits with $l=-1$ (red) enclose it. In the plane both close; on the cone the red orbits precess by $2\pi/\alpha$ per radial period.}
\label{fig:orbits}
\end{figure*}

The quantities above all refer to the radial motion, which is the part of the problem that the hyperboloid describes. The disclination, however, also acts on the angular motion, and there it produces a qualitative change with respect to the plane. In this subsection we follow the angle $\varphi$ along the classical orbits, show that orbits enclosing the apex precess, and relate this precession to the partial lifting of the Landau degeneracy found in Sec.~\ref{sec:model}. Hamilton's equations on the cone give an angular advance per radial period $2\pi/\omega_c$ of
\begin{equation}
\Delta\varphi = \begin{cases} 2\pi/\alpha, & \text{orbits enclosing the apex } (\nu<0),\\ 0, & \text{orbits not enclosing it } (\nu>0), \end{cases}
\label{eq:precession}
\end{equation}
up to the sense of rotation. We confirmed this by numerical integration to $10^{-5}$ (Fig.~\ref{fig:orbits}). In the plane, $\Delta\varphi=2\pi$ or $0$ and every cyclotron orbit closes after one period, whether or not it encloses a given point. On the cone, orbits that do not enclose the defect still close, but orbits that enclose it advance by $2\pi/\alpha$ and form rosettes: the full circle around the apex is shorter (longer) than $2\pi$ in the locally Euclidean angle, so a particle that goes once around the defect overshoots (falls short). When $1/\alpha$ is an integer, the radial and angular frequencies are commensurate and the motion is periodic, which corresponds to the special deficit angles of Ref.~\cite{Furtado1994}. For irrational $1/\alpha$ the motion is quasiperiodic. The change is qualitative because closure, a property of every orbit in the plane, is lost for one class of orbits.

The quantum counterpart follows from Eq.~\eqref{eq:E}. On the branch $\nu<0$, $\partial E_{n,l}/\hbar\partial l$ gives the angular frequency $\omega_\varphi=\omega_c/\alpha$, whereas on the branch $\nu>0$, $\omega_\varphi=0$. Orbits that do not enclose the defect close on themselves and form the infinitely degenerate branch, exactly as in the plane; orbits that enclose it precess and are the ones whose energies are shifted by the defect. Figure~\ref{fig:flat}(b) shows this partial lifting of the Landau degeneracy for the graphene values $\alpha=5/6$ and $7/6$: the $l\ge0$ states stay at $\hbar\omega_c/2$, while each $l<0$ state moves by $\hbar\omega_c|l|(1/\alpha-1)$ away from the flat ladder.

\begin{table*}[t]
\caption{Summary of the phase-space quantities, their defect-free values (level $n$, angular momentum $l$, $\alpha=1$) and their values on the cone. ``Kernel indep.'' quantities are the same in every admissible Wigner representation.}
\label{tab:summary}
\begin{ruledtabular}
\begin{tabular}{lllll}
Quantity & Plane ($\alpha=1$) & Cone & Kernel indep. & Change \\
\hline
Hyperboloid radius & $|l|/2$ & $|l|/2\alpha$ & yes & quantitative \\
Bargmann index $k$ & $(|l|+1)/2\in\{\frac12,1,\frac32,\dots\}$ & $(|l|/\alpha+1)/2\in\mathbb{R}$ & yes & qualitative \\
$\langle\xi\rangle$ & $2n+|l|+1$ & $2n+|l|/\alpha+1$ & yes & quantitative \\
$\mathrm{Var}(\xi)=\langle P^2\rangle$ & Eq.~\eqref{eq:mom2}, $\alpha=1$ & Eq.~\eqref{eq:mom2} & yes & quantitative \\
Turning points $\xi_\pm$ & Eq.~\eqref{eq:turning}, $\alpha=1$ & Eq.~\eqref{eq:turning} & yes & quantitative \\
Angular advance (orbits around defect) & $2\pi$ (closed) & $2\pi/\alpha$ (rosette) & yes & qualitative \\
Degeneracy of $l<0$ states & full & lifted if $|l|/\alpha\notin\mathbb{Z}$ & yes & qualitative \\
$l=0$ sector & --- & identical to the plane & yes & none \\
$\delta(\alpha)-\delta(1)$ & 0 & sign kernel dependent & no & none \\
\end{tabular}
\end{ruledtabular}
\end{table*}

\section{Conclusions}
\label{sec:conclusions}

We have given a phase-space description of Landau levels in an elastic medium with a disclination, built so that the defect-free plane is always available as the reference. The construction rests on the observation that the cone has lost the translations on which the conventional Wigner function is built, but it keeps rotations and dilations. Rotations reduce the problem to a radial phase space for each angular momentum, which turns out to be an $SU(1,1)$ hyperboloid whose invariant measure is the Liouville measure, and dilations become ordinary translations in $\ln\rho$. On this basis we constructed two Wigner functions. The covariant $SU(1,1)$ Wigner function has closed form for all levels but lacks the radial marginal, satisfies the trace condition only asymptotically and does not exist for $l=0$. The dilation Wigner function in $(\ln\rho,\rho p_\rho)$ has exact marginals and satisfies the trace condition in all sectors.

The disclination acts on each angular-momentum sector only by changing the strength of the centrifugal barrier, $l\to l/\alpha$, because the circumference around the defect is $2\pi\alpha\rho$. In phase space this rescales the radial hyperboloid by $1/\alpha$ and makes its Bargmann index non-(half-)integer, while the $l=0$ sector is blind to the defect. The quantitative consequences, which do not depend on the Wigner kernel, are the shift of the mean squared distance from the defect by $|l|(1/\alpha-1)$, the change of its variance and of the turning points of the Bohr--Sommerfeld orbits, which are exact here and form the common classical skeleton of both Wigner functions. The qualitative consequence is that cyclotron orbits that enclose the defect no longer close but precess with frequency $\omega_c/\alpha$; this is the phase-space origin of the partial lifting of the Landau degeneracy, which in the plane is complete. The Wigner negativity, by contrast, is present in every case but its dependence on the deficit angle has opposite signs in the $SU(1,1)$ and dilation representations, also when both satisfy the trace condition, so by itself it cannot be used as a signature of the defect. This negative result matters beyond the present model, because nonclassicality measures are often used to characterize the effect of geometry on quantum states, and our comparison shows that such statements require a kernel-independent check.

We mention three extensions. Superpositions of different $l$, needed for coherent states and for visualizing the precession and the Aharonov--Bohm-type holonomy~\cite{Furtado2006} in phase space, require a joint kernel that intertwines representations with different Bargmann indices. Screw dislocations enter as an effective flux, $l\to l-\beta k_z$, and call for a gauge-covariant formulation~\cite{Cembranos2024}. Finally, and most directly relevant for experiment, the construction applies to graphene. The values $\alpha=1/2$, $2/3$, $5/6$, $7/6$ and $4/3$ in Table~\ref{tab:neg} and Fig.~\ref{fig:neg} are exactly those of graphene nanocones with three, two and one pentagons and of one and two heptagons~\cite{Krishnan1997,Lammert2000}. Within the present Schr\"odinger model, the signatures of Sec.~\ref{sec:signatures} become concrete predictions for these systems. The mean squared radius of a Landau orbit around a single pentagon is larger than in flat graphene by $\Delta\langle\xi\rangle=|l|/5$, i.e., by $2|l|\ell_B^2/5$ in $\langle\rho^2\rangle$, and the angular precession frequency of orbits that enclose the apex is $6\omega_c/5$. For one, two and three pentagons $1/\alpha$ is $6/5$, $3/2$ and $2$, respectively, so only the three-pentagon cone has strictly periodic cyclotron motion. The next step is to repeat the construction for the squared Dirac equation, including the pseudospin and the valley-mixing fictitious flux~\cite{Lammert2004,Sitenko2007}, building on the exact Landau levels of Refs.~\cite{AmaroNeto2016,Oliveira2017,Oliveira2020}.

\begin{acknowledgments}
C.~F. acknowledges the Conselho Nacional de Desenvolvimento Cient\'{\i}fico e Tecnol\'ogico (CNPq) for partial financial support through a Research Productivity Fellowship (PQ 1A), Grant No.~311781/2021-7.

The author used Claude (Anthropic) as an assistant to edit the text, write the numerical codes, and check calculations and numerical results. The author reviewed all content and takes full responsibility for it.
\end{acknowledgments}

\section*{Data availability}
The data and codes that support the findings of this article are openly available~\cite{ZenodoCodes}.

\appendix
\section{Odd extension}
\label{app:ext}

A third construction extends $u(\tr)=\tr^{1/2}R(\tr)$ to the full line as an odd function and takes the ordinary Wigner function. It reproduces the radial marginal exactly, but its momentum variable has no intrinsic meaning on the half-line and it shows interference fringes with the mirror image near $\tr=0$. For $n=1$, $l=1$ its negativity volume is $0.555$, $0.536$, $0.521$ and $0.488$ for $\alpha=1/2$, $1$, $4/3$ and $2$, dominated by these fringes; even the $l=0$ ground state has $\delta=0.38$. The dilation Wigner function of Sec.~\ref{sec:WD} plays the same role without these artifacts.

\section{Numerical methods and accuracy}
\label{app:num}

Equations~\eqref{eq:WH}, \eqref{eq:delta1}, \eqref{eq:mom1}, \eqref{eq:mom2} and \eqref{eq:turning} are exact; numerics are used only to check them and to evaluate $\delta$ for $W_{\rm T}$ and $W_{\rm D}$. The closed form~\eqref{eq:WH} was compared with the matrix element $\langle k,n|S(2\zeta)|k,n\rangle$ obtained by exponentiating truncated $K_\pm$ matrices, with agreement to ten digits. $W_{\rm D}$ was computed from Eq.~\eqref{eq:WD} by fast Fourier transform on a uniform grid of 1024 points in $v\in[-14,4]$; normalization and both marginals agree with the exact distributions to $10^{-13}$. Repeating the calculation with 2048 points in $v\in[-18,5]$ changes $\delta$ by less than $10^{-4}$, which is the accuracy quoted in Table~\ref{tab:neg}. $W_{\rm T}$ was computed from Eq.~\eqref{eq:Phi} by a spherical transform on the hyperboloid, with the conical functions $P_{-1/2+i\lambda}(\cosh\tau)$ obtained from their integral representation and $\lambda\le45$. For all entries of Table~\ref{tab:neg}, $\int W_{\rm T}^2\,d\mu$ equals $1$ to $10^{-5}$, and smoothing $W_{\rm T}$ with the kernel $\Phi_k^{1/2}$ recovers the exact Husimi function to $10^{-6}$ for the values of $k$ tested. The radial action $J_r$ of the Bohr--Sommerfeld orbits was obtained by adaptive quadrature and equals $n+1/2$ to ten digits for $\nu=1/2$, $1$, $6/5$ and $2$ and $n=0,1,2$. Classical orbits were integrated with an adaptive Runge--Kutta method with relative tolerance $10^{-10}$, and the precession angle agrees with Eq.~\eqref{eq:precession} to $10^{-5}$.

\end{document}